\documentclass[conference,compsoc]{IEEEtran}
\IEEEoverridecommandlockouts

\usepackage[T1]{fontenc}
\usepackage{newtxtext}

\usepackage{cite}
\usepackage{amsmath,amssymb,amsfonts}
\usepackage{graphicx}
\usepackage{textcomp}
\usepackage{xcolor}
\usepackage{booktabs}
\usepackage{multirow}
\usepackage{url}
\usepackage{algorithm}
\usepackage[noend]{algpseudocode}
\def\BibTeX{{\rm B\kern-.05em{\sc i\kern-.025em b}\kern-.08em
    T\kern-.1667em\lower.7ex\hbox{E}\kern-.125emX}}

\begin{document}

\title{Does the LLM Earn Its Place? Benchmark Validity and\\
a Deployable Cascade for LLM-Based CVE Triage}

\author{\IEEEauthorblockN{Kazi Samin Mubasshir}
\IEEEauthorblockA{\textit{Purdue University}\\
West Lafayette, IN, USA\\
kmubassh@purdue.edu}
\and
\IEEEauthorblockN{Stanislava Soro}
\IEEEauthorblockA{\textit{Amazon Web Services}\\
Boston, MA, USA\\
ssoro@amazon.com}
\and
\IEEEauthorblockN{Yi Fan}
\IEEEauthorblockA{\textit{Amazon Web Services}\\
New York, NY, USA\\
fnyi@amazon.com}
}

\maketitle

\begin{abstract}
Cyber-threat-intelligence teams triaging newly disclosed CVEs need to separate remote code execution (RCE), server-side request forgery (SSRF) and XML external entity (XXE) disclosures, the three classes most commonly chained into cloud credential theft. Large language models are increasingly proposed as the classifier for this step. But LLM evaluations skip two things a deployed pipeline actually needs. The first is a lexical baseline and the second is a signal that tells an operator when to escalate. Self-reported model confidence is uncalibrated and model-dependent, and prompt whitespace alone can move accuracy. To solve these problems we propose (i) a cascade that invokes the LLM only when the regex does not
name the class in the description, reaching \textbf{0.963} accuracy on a 1{,}446-CVE pool while sending only \textbf{7.3\%} of entries to the model, which beats keyword-only and LLM-on-everything at a very low inference cost; (ii) an auditable codebook-based annotation method that replaces free-form
classification with constrained rule application; and (iii) a head-to-head comparison of three selective-prediction signals, finding that label agreement across runs is the best-calibrated escalation signal.
\end{abstract}


\section{Introduction}
Vulnerability triage is where cyber-threat-intelligence work begins. Tens of thousands
of CVEs are disclosed every year, and a security team's first question about a new
entry is what kind of flaw it is: whether it grants code execution, whether it is one
of the request-forgery or parser flaws routinely chained into credential theft, or
whether it is something that can wait. Three classes matter most for cloud-facing
infrastructure. Server-Side Request Forgery (SSRF, CWE-918) induces a server into
issuing requests it should not~\cite{owasp_ssrf, cwe_ssrf}. In a cloud deployment
those requests can reach the instance metadata endpoint that returns IAM
credentials~\cite{ssrf-imds2023}, the Capital One breach followed exactly this
path~\cite{capitalone2019digital}. XML External Entity (XXE, CWE-611) processing allows
arbitrary file reads and can be turned into an SSRF
primitive~\cite{xxe-cwe2024}. Remote Code Execution (RCE) is what an attacker uses once
inside. Credential compromise is a leading initial-access vector for cloud
incidents~\cite{google2024threat, ibm2024xforce}, so separating these three classes
from the long tail is a genuinely useful triage step. The CVE record does not answer
the question directly~\cite{CVEProjectcvelistV5}. It carries free text, sometimes a
CWE, and a CVSS score~\cite{cvss2024, mell2007complete} that is widely observed to
correlate poorly with real-world exploitability.

Because CVE descriptions are short, inconsistent free text, large language models look
well suited to this task. They need no labeled training data, adapt to new phrasing
without retraining, and emit a human-readable rationale alongside a label. A growing
literature applies them to CVE analysis and severity
estimation~\cite{cve-bert, Cve-llm, VulnSage2025Prompt,
marchiori2025llmsclassifycvesinvestigating}, generally reporting accuracies above $95\%$.
What that literature almost never reports is what the accuracy should be compared
against, or whether a practitioner can tell when to believe an individual prediction.

The practical stakes of these two gaps are operational. A Cyber Threat Intelligence (CTI) pipeline processes
disclosure feeds continuously, and every low-quality prediction either consumes
analyst time in the escalation queue or auto-closes a real bug. Without
a lexical baseline on the same set, a team cannot know whether a hosted LLM is buying
anything a regex would not, and therefore cannot justify its inference
bill or its dependency on an external endpoint. Without a trusted confidence signal,
that same team cannot tell which of today's predictions to auto-accept and which to
route to a human. Both gaps translate directly into wasted analyst hours and missed
remediations, which is why we need to treat them as first-order concerns rather
than as secondary robustness checks.

To solve these challenges, we build: (1) A \emph{deployable cascade} in which the regex classifies first and the LLM is
invoked only when no class term appears in the description. On a pool of 1{,}446 CVEs
the cascade reaches 0.963 accuracy while calling the LLM on just 7.3\% of entries, and
it is significantly better than either component alone at roughly a fourteenth of the
inference cost.
(2) An \emph{auditable} annotation method that inverts the usual use of LLMs for
labeling. Rather than asking a model to classify, we hand it the written codebook and
require constrained rule application with machine-checkable citations, reaching
$\kappa = 0.898$ against human review.
(3) A \emph{head-to-head} comparison of three selective-prediction signals, evaluated
with risk coverage curves and a cross-CVE null baseline for the embedding-similarity
signal that prior work does not report. We find that calibration and ranking pick
different signals, so which to deploy depends on whether an operator needs a threshold
or a work queue.
(4) Two \emph{measurement hazards} that shape all of the above: an eleven-pattern lexical
baseline that ties a frontier model on the usual benchmark, and prompt whitespace alone
that moves accuracy by up to 4.1 points deterministically.

\section{Related Work}
\label{sec:related}
\noindent\textbf{Vulnerability detection and CVE analysis with LLMs.}
Most deep-learning work on vulnerabilities operates on source code
(VulDeePecker~\cite{Li2018VulDeePecker}, its multiclass
successor~\cite{Zou2020mVulDeePecker}, and VulBERTa~\cite{Hanif2022VulBERTa}), which is
the complementary setting to CTI triage where only a textual advisory is available. On
the description-only setting, CVE-BERT fine-tunes BERT for CWE
classification~\cite{cve-bert} and CVE-LLM adds an ontology-assisted fine-tuned
LLM~\cite{Cve-llm}; both establish that transformer models can map disclosure text to
vulnerability categories, but neither reports whether the model knows when it is wrong
and CVE-LLM requires curated ontological input rather than operating zero-shot.
VulnSage~\cite{VulnSage2025Prompt} studies structured prompting strategies such as
Chain-of-Thought and think-and-verify, and other work estimates CVSS scores from raw
text~\cite{WunderShedding2024, marchiori2025llmsclassifycvesinvestigating}. Prior
evaluations also flag inconsistent LLM reasoning and sensitivity to prompt
structure~\cite{Lin2025LLMvulnEval, Panebianco2025ZeroShot}.

\noindent\textbf{Baselines and construct validity.} Prior LLM-for-CVE evaluations
rarely report a trivial lexical baseline on the same set, though related concerns
about labels derived from the same artifact that forms the model input have surfaced
in the vulnerability-detection literature~\cite{Lin2025LLMvulnEval,
Panebianco2025ZeroShot}. 

\noindent\textbf{Confidence, calibration, and selective prediction.} Calibration has
standard scalar measures~\cite{naeini2015obtaining, guo2017calibration,
brier1950verification}, and selective classification is the deferral framework we
adopt~\cite{geifman2017selective}. Verbalized LLM confidence is known to be poorly
calibrated~\cite{xiong2024canllms}, and self-consistency across
generations~\cite{wang2023selfconsistency} is a stronger signal. 

\noindent\textbf{Adjacent lines.} There are two adjacent lines of work with our approach. LLM-assisted vulnerability
repair~\cite{VulRepair, nong2025appatchautomatedadaptiveprompting, Hammond2023ExaminingZeroShot}
targets remediation once a vulnerability is already understood and prioritized, and
therefore sits downstream of the classification step we study. Synthetic vulnerability
generation~\cite{VULGEN, Yu2022Generating, VGX} sits upstream, augmenting the training
and test data that a detection or classification system would consume.
\section{Detailed Design}
\label{sec:design}
\noindent\textbf{Threat model and setting.} The framework consumes a live CVE
disclosure feed and emits, for each new record, a class plus an escalation decision.
Downstream consumers include ticket prioritization (an RCE moves ahead of an XSS in the
same sprint), patch-window planning, and threat-intelligence briefings. Adversaries are
not part of the threat surface: CVE text is authored by vendors, coordinators, and
researchers, and the classifier trusts that input. Two failure modes are, however, in
scope: a real RCE labeled \emph{Other}, which delays remediation of a critical bug, and
noisy self-reported confidence that causes the pipeline to auto-accept an error. The
design targets both.

\noindent\textbf{Task.} Given a CVE description $d$, we assign a class
$y \in \{\mathrm{RCE}, \mathrm{SSRF}, \mathrm{XXE}, \mathrm{Other}\}$ and emit a score
$c$ that decides whether the prediction is accepted automatically or escalated to an
analyst. Because the component is advisory, the design goal is a good split between
what is auto-accepted and what a human sees. Errors are asymmetric: labeling a real RCE
as \emph{Other} pushes a critical bug down the queue, while the reverse costs only a
few analyst minutes, which motivates favoring recall on the three vulnerable classes.

\noindent\textbf{Cascade classifier.} Our deployable configuration has two stages
(Algorithm~\ref{alg:cascade}). Stage~1 is an eleven-pattern regex over the description;
if any RCE, SSRF, or XXE term matches, that label is emitted and no LLM call is made.
Stage~2 fires only when no term matches: the description is then sent to the LLM, which
returns a class, a verbalized confidence, and a rationale. When escalation is required,
Stage~2 samples $N$ independent runs (\S\ref{sec:defer-design}) and returns their
agreement rate as the score. The intuition is that the regex handles the explicit
majority without the model's occasional over-reasoning, while the model handles the
inferential minority the regex cannot reach. \S\ref{sec:eval-cascade} shows the split is
the right one, and \S\ref{sec:abl} confirms it with a paired McNemar test.

\begin{algorithm}[t]
\caption{Cascade classifier for CVE triage.}
\label{alg:cascade}
\small
\begin{algorithmic}[1]
\Require CVE description $d$; patterns $\mathcal{P}$; prompt $T$; ensemble size $N$
\Ensure class $y$; escalation score $c \in [0,1]$
\ForAll{$p \in \mathcal{P}$ (in fixed order)}
    \If{$p$ matches $d$}
        \State \Return $(p.\text{class},\; 1)$ \Comment{Stage 1: no LLM call}
    \EndIf
\EndFor
\State $R \gets \{\text{LLM}(T, d) : i = 1, \ldots, N\}$ \Comment{Stage 2}
\State $y \gets \operatorname{mode}(\{r.\text{class}\}_{r \in R})$
\State $c \gets |\{r \in R : r.\text{class} = y\}| / N$ \Comment{label agreement}
\State \Return $(y,\; c)$
\end{algorithmic}
\end{algorithm}

\noindent\textbf{Auditable codebook-based annotation.}
\label{sec:label}
Building the pool required labels that the scraped categories could not reliably
supply (\S\ref{sec:eval-anno}), and asking an LLM to classify would be circular because
classification is the task under evaluation. We therefore invert the usual pattern:
the labeler receives the \emph{written codebook} and returns four fields, namely the
label set, the codebook section it applied, a flag for the known-ambiguous
overflow-versus-RCE boundary, and verbatim evidence from the description. Two of those
four are machine-checkable, and a reply is rejected if the cited section does not exist
or if the evidence is not a substring of the input. Every label therefore ships with
the rule that produced it and the span that justified it, so oversight reduces to
citation-checking rather than re-reading. We also fixed the codebook's own ambiguity:
the phrase ``heap-based buffer overflow \ldots allows an attacker to execute code''
fits both the positive RCE rule and the negative memory-corruption rule, and we
resolve this by declaring that \emph{stated impact wins over mechanism}, which matches
CVSS scoring practice and majority human review.

\noindent\textbf{Escalation signals.}
\label{sec:defer-design}
We compare three selective-prediction~\cite{geifman2017selective} signals: (a)
verbalized self-reported confidence from a single call; (b) agreement across
$N{=}10$ independent runs of the label prediction; and (c) the mean pairwise cosine
similarity of the ten rationale embeddings. Ranking predictions by any of these
signals, accepting the top $k$, and escalating the remainder yields a risk--coverage
curve, and we score each signal by AURC, ECE, and Brier against the codebook labels.

\section{Implementation}
\label{sec:impl}
\noindent\textbf{Data.} We use three sets, two of them subsets of the third. The
\emph{headline set} contains 219 unique CVEs, each reviewed by the authors against the codebook. The \emph{pool} contains
1{,}446 CVEs, a superset of the headline set, drawn from ten finer-grained categories
(RCE, SSRF, XXE, XSS, CSRF, DoS, overflow, SQL injection, information leak, and
privilege escalation), which are collapsed into the four target classes; its labels are
raw scraped categories that never passed through the codebook. The \emph{relabeled
subset} contains 299 CVEs and is where every calibration and escalation number is
measured. It is a 300-CVE sample of the pool, stratified by fine-grained category and
taking all contested overflow-versus-RCE cases in full, relabeled by the codebook
labeler of \S\ref{sec:label}; 299 of the 300 replies parsed. We measure escalation
there rather than on either other set for two reasons: the pool's scraped labels
disagree with reviewed gold on 7.8\% of the CVEs the two share, which is the same order
as the error being measured and so cannot support calibration, while the headline set
yields only two errors in total, too few to trace a risk--coverage curve. A CVE that
satisfies more than one rule keeps every applicable label, and scoring credits any
overlap, since forcing a single label onto a multi-capability CVE would be arbitrary.

\noindent\textbf{Models and prompting.} All headline numbers use Claude~Opus~5 through
its hosted inference API with a tuned zero-shot prompt over 10 independent runs on
all 219 CVEs (2{,}190 calls, zero parse failures). Consistency runs use non-greedy sampling, while
every cross-model or cross-prompt comparison uses greedy decoding.
\S\ref{sec:eval-crossmodel} sweeps 15 further models spanning the Claude, Llama,
Mistral, DeepSeek, GLM, Qwen, Kimi, and Gemma families. The prompt template
($\approx$374 tokens) instructs the model to emit strict JSON with the four required
fields and forbids labels outside the closed set:
\begin{quote}\small\itshape
You are a security analyst classifying CVEs. Read the CVE description below and return
JSON with fields \texttt{label} (one of \texttt{RCE, SSRF, XXE, Other}), \texttt{confidence}
(\texttt{High, Medium, Low}), \texttt{rule} (which codebook rule applied), and
\texttt{evidence} (the exact substring you used). Description: \{$d$\}.
\end{quote}

\noindent\textbf{Keyword baseline.} Eleven case-insensitive patterns matched in order (no
match $\rightarrow$ \emph{Other}). \textbf{XXE:} \texttt{xml external entit},
\texttt{\textbackslash bxxe\textbackslash b}, \texttt{external entity}. \textbf{SSRF:}
\verb|server[- ]side request forgery|, \texttt{\textbackslash bssrf\textbackslash b}.
\textbf{RCE:} \texttt{remote code execution}, \texttt{arbitrary code},
\texttt{command execution}, \texttt{code injection}, \texttt{command injection},
\texttt{execute .* code}.

\noindent\textbf{Statistics.} Every reported accuracy carries a Wilson score interval,
and every comparison we draw a conclusion from uses an exact binomial McNemar test on
the paired predictions (exact rather than $\chi^2$ because the discordant counts are
single-digit). We deliberately do not rank methods or models by gaps their intervals do
not support.

\section{Evaluation}
\label{sec:eval}
\subsection{LLM vs.\ non-LLM baselines}
\label{sec:eval-baselines}
On the headline set, Claude~Opus~5 reaches an accuracy of 0.991
(95\% CI [0.967, 0.998]) with a macro F1 of 0.992, and only two CVEs are misclassified.
Both errors sit on the RCE-versus-Other boundary; inspecting each shows the model
quoting the description accurately while disagreeing with our gold label about where the
category line falls. Table~\ref{tab:baselines} places five non-LLM baselines on the
identical set, and every learned baseline is clearly beaten. The exception is the
cheapest method: an eleven-pattern regex (Appendix~\ref{app:supp}) reaches 0.973, and
although the LLM is right
on all four discordant CVEs and the regex on none, four discordant pairs are not enough
for an exact McNemar test to reject chance ($p = 0.125$). The defensible claim is
therefore narrow: eleven regex patterns are within two accuracy points of a frontier LLM
on this benchmark, and establishing that the LLM is genuinely better needs a larger or
harder set than the community currently uses.

\begin{table}[t]
\centering
\caption{Non-LLM baselines on the same 219-CVE set, with multi-label-aware scoring, Wilson
intervals, and exact McNemar tests against the LLM.}
\label{tab:baselines}
\small
\setlength{\tabcolsep}{3.5pt}
\begin{tabular}{@{}lccc@{}}
\toprule
\textbf{Method} & \textbf{Acc.} & \textbf{95\% CI} & \textbf{$p$ vs LLM} \\
\midrule
Keyword / regex rules            & 0.973 & [.942,\,.987] & $0.125$ \\
CWE-mapping rule                 & 0.877 & [.827,\,.914] & ${<}10^{-6}$ \\
TF-IDF + logreg (CV)             & 0.927 & [.885,\,.955] & $10^{-4}$ \\
Embedding + logreg (CV)          & 0.849 & [.796,\,.891] & ${<}10^{-8}$ \\
TF-IDF + logreg (held-out)       & 0.941 & [.901,\,.965] & $0.003$ \\
\midrule
\textbf{LLM (Claude Opus 5)}     & \textbf{0.991} & [.967,\,.998] & n/a \\
\bottomrule
\end{tabular}
\end{table}

\subsection{Cascade performance}
\label{sec:eval-cascade}
\begin{figure}[t]
  \centering
  \includegraphics[width=\linewidth]{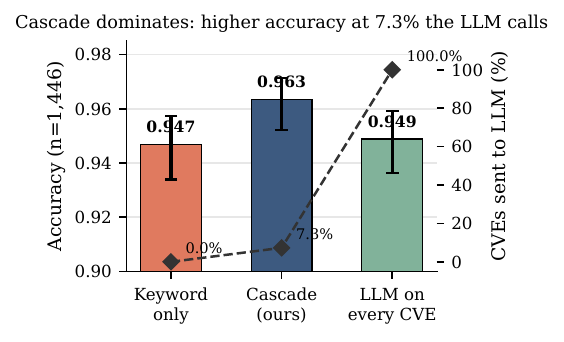}
  \caption{Accuracy on the same 1{,}446 CVEs (bars, Wilson intervals) against the share of
  CVEs sent to the LLM (dashed line). The cascade is strictly more accurate than either
  component while paying for 7.3\% of the calls.}
  \label{fig:cascade}
\end{figure}

Measured on the 1{,}446-CVE pool, the cascade reaches \textbf{0.963} accuracy
(95\% CI [0.952, 0.971]) while sending only \textbf{7.3\%} of CVEs to the LLM, and it
is significantly better than the regex alone ($p = 0.0006$) and than the LLM alone
($p = 0.0003$) (Fig.~\ref{fig:cascade}). The design has two operational payoffs beyond
accuracy: latency for 93\% of entries becomes local, and the system degrades
gracefully, since if the inference endpoint drops throughput continues at regex quality
on the bulk of traffic instead of stalling.

\subsection{Escalation signals}
\label{sec:eval-defer}
Table~\ref{tab:defer} scores the three signals on the 299-CVE relabeled subset
(\S\ref{sec:impl}),
each with $N{=}10$ runs, and the verdict splits: label agreement is by far the best
\emph{calibrated} (ECE 0.047, over 4$\times$ better than rationale agreement), while
rationale similarity is the best \emph{ranker} (AURC 0.016, over 3$\times$ better than
label agreement). These answer different operational questions, since a
fixed-threshold auto-accept operator wants calibration while a work-queue operator
wants ranking; label agreement is also the cheaper of the two, needing no embedding
model. Self-reported confidence calibrates poorly (ECE 0.131): it is close to
degenerate, with 239 of the 299 CVEs landing in the top bin, and on the headline set its
mean is in fact marginally \emph{higher} on the CVEs the model got wrong, so we
recommend against showing it to analysts as a number. Finally, the cross-CVE cosine null
on this subset is 0.361 over 19{,}932 sampled pairs, so a within-CVE similarity of 0.915
gives 0.554 of separation from the noise floor.

\begin{table}[t]
\centering
\caption{Escalation signals on the 299-CVE relabeled subset of the pool
(\S\ref{sec:impl}), $N = 10$ runs. Lower is better in all three columns. Estimates against
machine labels of measured quality ($\kappa = 0.898$).}
\label{tab:defer}
\small
\begin{tabular}{@{}lccc@{}}
\toprule
\textbf{Signal} & \textbf{AURC} & \textbf{ECE} & \textbf{Brier} \\
\midrule
Label agreement (10 runs)  & 0.054 & \textbf{0.047} & \textbf{0.047} \\
Rationale agreement        & \textbf{0.016} & 0.201 & 0.098 \\
Verbalized (self-reported) & 0.019 & 0.131 & 0.131 \\
\bottomrule
\end{tabular}
\end{table}

\subsection{Annotation quality}
\label{sec:eval-anno}
We audit the codebook labeler against the human-reviewed CVEs, none of which it
sees while labeling: 218 of the 219 replies parsed and are scored here
(Table~\ref{tab:label}). It reaches $\kappa = 0.898$ (conventionally
almost perfect) and beats the scraped categories it replaces on every measure. Of the
five remaining disagreements, two apply the ambiguity rule we just wrote (and are not
counted as wins), two are independent evidence that the labeler applies the codebook
more consistently than human annotators did, and one is a genuine miss. This licenses
two uses of the labels, namely paired comparisons and calibration \emph{estimates}
when the audit figure is quoted alongside; it does not license treating them as ground
truth.

\begin{table}[t]
\centering
\caption{Automated codebook application vs.\ scraped labels, both scored on the same 218
human-reviewed CVEs. ``Any-overlap'' credits a prediction that shares at least one label.}
\label{tab:label}
\small
\begin{tabular}{@{}lccc@{}}
\toprule
\textbf{Label source} & \textbf{Exact set} & \textbf{Any-overlap} & \textbf{$\kappa$} \\
\midrule
Scraped categories          & 0.922 & 0.932 & n/a \\
\textbf{Automated codebook} & \textbf{0.940} & \textbf{0.977} & \textbf{0.898} \\
\bottomrule
\end{tabular}
\end{table}

\subsection{Cross-model robustness}
\label{sec:eval-crossmodel}
Holding the prompt and the 219-CVE set fixed and swapping only the model over 15
further configurations --- three further closed Claude tiers and twelve open-weight or
third-party models (Appendix~\ref{app:supp}) --- three observations follow. First, the
task is not model-specific: 13 of the 15 land within six accuracy points of the
headline, and four vendors besides ours reach 0.977. Second, open weights are
competitive: GLM-5, Llama~3.3~70B, Mistral~Large, and DeepSeek-R1 in thinking mode all
tie for the second-best score, which matters for teams that cannot send disclosure text
to a hosted endpoint. Third, capacity has a floor: the 8B model drops to 0.767. Six of
the 15 are not statistically distinguishable from Opus~5 by an exact McNemar test, so we
report no ranking within that group. Every configuration holds SSRF and XXE F1 at or
above 0.96 and concentrates its errors on the RCE-versus-Other boundary, which is
further evidence that this boundary is a label problem rather than a modeling problem.

\subsection{Per-class error shape}
\label{sec:eval-perclass}
\begin{figure}[t]
  \centering
  \includegraphics[width=0.9\linewidth]{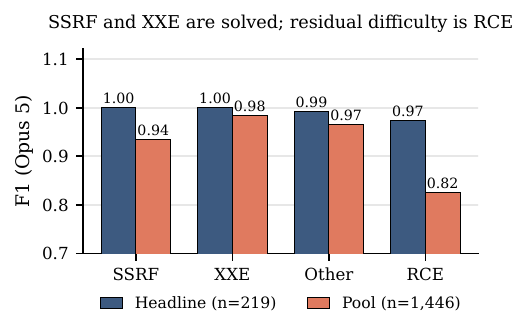}
  \caption{Per-class F1 for Opus~5. In each pair the left (dark) bar is the 219-CVE
  headline set and the right (light) bar is the 1{,}446-CVE pool: SSRF 1.00 / 0.935,
  XXE 1.00 / 0.984, Other 0.992 / 0.966, RCE 0.974 / 0.825. Every dip is on RCE, and only
  the pool shows a precision--recall asymmetry there (0.749 against 0.919), consistent
  with a label-definition problem.}
  \label{fig:perclass}
\end{figure}

Fig.~\ref{fig:perclass} breaks F1 down by target class. SSRF and XXE reach
F1 = 1.00 on the headline set and 0.935 and 0.984 respectively on the pool, because their
disclosure language is formulaic and the CWE mapping is near one-to-one. All residual
error concentrates on the RCE-versus-Other boundary, but the two sets fail there
differently. On the headline set the errors are symmetric and there are barely any:
precision and recall are both 0.974, one false negative and one false positive across 39
RCEs. On the pool the model clearly over-calls, with precision 0.749 against recall
0.919. Both patterns are consistent with the codebook ambiguity discussed in
\S\ref{sec:design}, since without the stated-impact-wins-over-mechanism rule human
annotators disagreed on 17 of these boundary cases and CWE-122 (heap overflow) does not
encode the capability. All sixteen configurations in the sweep keep SSRF and XXE F1 at or
above 0.96 while leaving their errors on this one boundary, which we take as stronger
evidence that the boundary is a definition problem than any single accuracy delta could
be.

\section{Ablation Study}
\label{sec:abl}
\subsection{Literal vs.\ non-literal split}
\label{sec:abl-literal}
\begin{figure}[t]
  \centering
  \includegraphics[width=\linewidth]{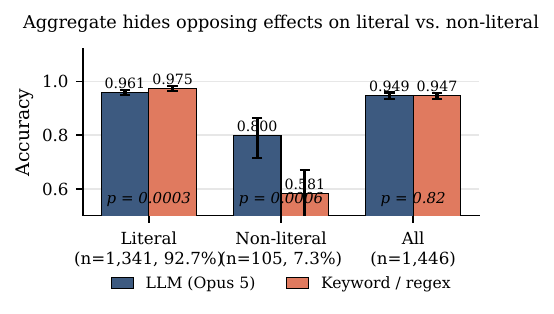}
  \caption{The aggregate hides two significant, opposing effects. The regex wins on
  literal descriptions ($p = 0.0003$); the LLM wins on non-literal ones ($p = 0.0006$).
  The pooled numbers differ by 0.2 points ($p = 0.82$).}
  \label{fig:literal}
\end{figure}

Why is the regex so strong? Our diagnosis is that the task as commonly formulated is
partly circular, since gold labels derived from category assignments that were
themselves derived from the description make the labels partly recoverable by string
matching. We test this by partitioning the set on whether the description names the
gold class outright, using either the full name or the standard acronym. To avoid any
trivial overlap, the partition uses a \emph{strictly narrower} pattern set than the
keyword classifier: it excludes inferential phrasings such as ``arbitrary code'' and
``execute \ldots code'' that the keyword rule matches. On the pool, 92.7\% of
descriptions state the class literally, and splitting on that reveals two significant
effects of opposite sign (Table~\ref{tab:literal}, Fig.~\ref{fig:literal}):

\begin{itemize}
  \item \textbf{Non-literal} ($n{=}105$): LLM 0.800 versus regex 0.581, a 22-point gap
  over 43 discordant cases at $p = 0.0006$; semantic inference earns its cost here.
  \item \textbf{Literal} ($n{=}1{,}341$): regex 0.975 versus LLM 0.961 at
  $p = 0.0003$; extra reasoning is mildly harmful, because the model occasionally
  reasons past a plain statement that a string match simply accepts.
  \item The two effects nearly cancel, so the pooled numbers differ by only 0.2
  points at $p = 0.82$: precisely how a benchmark can report ``no difference'' while
  hiding two significant effects of opposite sign.
\end{itemize}
The cascade design of \S\ref{sec:eval-cascade} is exactly the router these two effects
motivate.

\begin{table}[t]
\centering
\caption{Accuracy by whether the description states the gold class. The aggregate is
dominated by the literal majority; methods separate only on the non-literal remainder.}
\label{tab:literal}
\small
\begin{tabular}{@{}llccc@{}}
\toprule
 & \textbf{Method} & \textbf{All} & \textbf{Literal} & \textbf{Non-lit.} \\
\midrule
\multirow{4}{*}{\rotatebox{90}{\small $n=219$}}
 & LLM (Opus 5)         & \textbf{0.991} & 0.995 & \textbf{0.947} \\
 & Keyword / regex      & 0.973 & 0.990 & 0.789 \\
 & TF-IDF logreg (h/o)  & 0.941 & 0.965 & 0.684 \\
 & $p$ (LLM vs kw)      & 0.125 & 1.0 & 0.25 \\
\midrule
\multirow{4}{*}{\rotatebox{90}{\small $n=1{,}446$}}
 & LLM (Opus 5)         & 0.949 & 0.961 & \textbf{0.800} \\
 & Keyword / regex      & 0.947 & \textbf{0.975} & 0.581 \\
 & $p$ (LLM vs kw)      & 0.82 & $\mathbf{0.0003}$ & $\mathbf{0.0006}$ \\
 & $n$ per column       & 1{,}446 & 1{,}341 & 105 \\
\bottomrule
\end{tabular}
\end{table}

\subsection{Cost}
\label{sec:abl-cost}
Our prompt template is $\approx$374 tokens and the mean CVE description adds
$\approx$80, so a single classification costs $\approx$455 input tokens, and the
measured output averages 124 tokens. Per 1{,}000 CVEs, this is 0.45M input tokens if
the model sees every entry once. The cascade sends only 7.3\% of entries and therefore
cuts the bill $\approx$13.8$\times$, to 0.03M input tokens per 1{,}000 CVEs; running
$N{=}10$ times to produce the escalation signal multiplies this by ten, to 0.33M,
which is still an order of magnitude cheaper than a single pass over everything. On
Opus~5 the ten runs buy \emph{no} accuracy at all, since all ten runs score
identically; they exist purely to produce the escalation signal, and a team that does
not need escalation should skip them. Output length varies eightfold across models
(49 tokens for Llama~3.3~70B, 417 for DeepSeek-R1), and the cheapest model in the
sweep is among the most accurate.

\subsection{Prompt formatting sensitivity}
\label{sec:abl-prompt}
Two of our own result tables put Claude~Sonnet~4.5 3.2 points apart --- 0.936 in the
model sweep against 0.968 in the prompt-tuning baseline --- on what should have been the
same prompt over the same data. We initially assumed sampling noise, but that could
not be the cause: the model is effectively deterministic here (sd~$= 0.000$; 98.6\% of
CVEs receive one label on every run). The actual cause was that the two prompt strings
differed in leading whitespace and nothing else. Widening from that one pair to all
three whitespace variants under greedy decoding, Sonnet~4.5 spans \textbf{4.11 accuracy
points} (0.936 to 0.977, $p = 0.004$), so the 3.2-point discrepancy we happened to
notice is not even the widest pair. Opus~5 moves by only 0.46 points, and each
variant reproduces its matching published number exactly (Appendix~\ref{app:supp}).
Since one to four points is the typical size of a claimed improvement at this
benchmark scale, and since the effect is deterministic and therefore invisible to
repeated runs, we argue that prompt and model comparisons need byte-level prompt
diffing and ideally a formatting-perturbation band alongside the point estimate.

\section{Discussion}
\label{sec:discuss}
\noindent\textbf{Model upgrade.} We name the model and sampling regime for every reported number and release the raw per-run predictions so that downstream statistics survive across models in future.

\noindent\textbf{Training-data contamination.} Training-data contamination is not directly testable here, since every CVE in our sets predates the model's stated cutoff; accuracy stratified by year is flat between 0.94 and 0.97, which is weak evidence against
memorization but not a substitute for a true temporal split. We classify from the
description text alone, with no patch and no full CWE or CVSS context. A keyword audit
of our test set finds that only 4.6\% of CVEs mention a cloud platform, orchestrator,
SDK, or identity service, so the cloud framing motivates \emph{which} classes to
separate rather than making a cloud-specific claim; all descriptions are English.

\noindent\textbf{Deployment considerations.} A CTI team dropping this into an existing
pipeline needs three things beyond aggregate accuracy. The first is a fallback path,
which the cascade already provides: if the inference endpoint drops, the regex handles
the 93\% majority at unchanged quality. The second is an escalation queue, and
\S\ref{sec:eval-defer} recommends label agreement across ten runs for auto-accept
thresholds, rationale similarity for work-queue ordering, and never showing
self-reported confidence to analysts. The third is cost transparency: the cascade
adds only $\approx$0.03M input tokens per 1{,}000 CVEs, which is small enough to run
continuously against a disclosure feed on any commercial pricing tier. What the
pipeline does \emph{not} handle is the RCE-versus-Other boundary at the codebook
level, since the labeling rule in \S\ref{sec:design} shifts that boundary but does not
remove it, and any deploying team should publish its own convention.

\section{Conclusion}
In this work we show  that existing LLM-for-CVE evaluations report >0.95 accuracy but rarely include a lexical baseline or an escalation signal, both of which turn out to be load-bearing for a deployable pipeline. We also show that an eleven-pattern regex can get within two accuracy points of a frontier LLM, and 92.7\% of CVEs simply name their class in the description. Based on these evidence, we argue that the right pipeline is therefore neither the LLM alone nor the regex alone but a cascade that routes on that signal, reaching 0.963 accuracy at a fourteenth of the inference cost. We also show that for escalation to human analyst, agreement across multiple runs is both the best-calibrated signal and the cheapest to compute.

\begin{table}[h]
\centering
\caption{Summary of every deployable configuration on the 1{,}446-CVE pool. Cost is input
tokens per 1{,}000 CVEs at $\approx$ 4 chars/token; Wilson intervals shown.}
\label{tab:summary}
\small
\setlength{\tabcolsep}{3pt}
\begin{tabular}{@{}lccc@{}}
\toprule
\textbf{Configuration} & \textbf{Acc.} & \textbf{95\% CI} & \textbf{Cost / 1k} \\
\midrule
Keyword only (regex)           & 0.947 & [.934,\,.957] & 0 tok. \\
LLM (1 run)                    & 0.949 & [.936,\,.959] & 0.45M \\
LLM (10 runs, majority)        & 0.949 & [.936,\,.959] & 4.50M \\
\textbf{Cascade (ours)}        & \textbf{0.963} & [.952,\,.971] & \textbf{0.03M} \\
Cascade + 10 runs (escalation) & 0.963 & [.952,\,.971] & 0.33M \\
\bottomrule
\end{tabular}
\end{table}

\section*{LLM Usage Statement}
LLMs are the object of study and are integral to the methodology, with three distinct
uses. First, as the system under evaluation: Claude~Opus~5 and fourteen further models
classify CVE descriptions. Second, as an annotation tool: Claude~Sonnet~4.5 applies the written codebook (\S\ref{sec:label}), audited against 219 human-reviewed CVEs at $\kappa = 0.898$; we do not treat these machine labels as ground truth, and the labeler shares a pretraining lineage with the evaluated system, a residual dependency that no prompt design removes. Third, editorially, and all LLM edited text were inspected carefully by the authors. All data are public CVE records, and no new exploits are introduced.

\bibliographystyle{IEEEtran}
\bibliography{ref}

\appendices
\section{Supporting Results}
\label{app:supp}
\begin{figure}[t]
  \centering
  \includegraphics[width=0.98\linewidth]{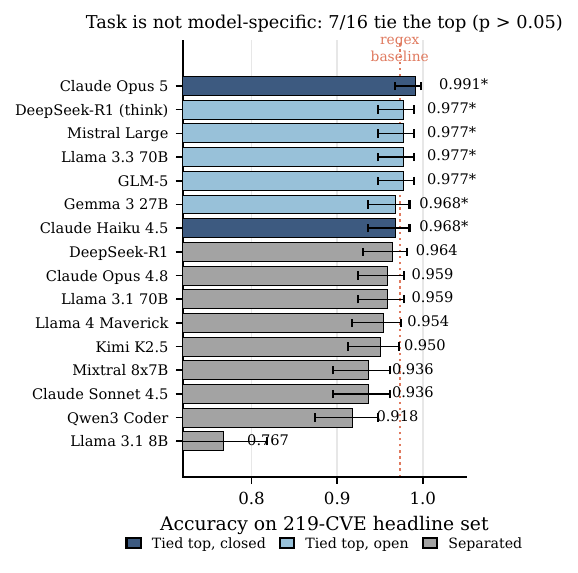}
  \caption{All sixteen configurations in the released artifact, ranked by accuracy on the
  219-CVE headline set. Stars mark the seven not distinguishable from the top by an exact
  McNemar test at $p = 0.05$: Opus~5 itself plus the six challengers \S\ref{sec:eval-crossmodel}
  reports. The dotted line is the eleven-pattern regex baseline.}
  \label{fig:sweep}
\end{figure}

\begin{figure}[t]
  \centering
  \includegraphics[width=\linewidth]{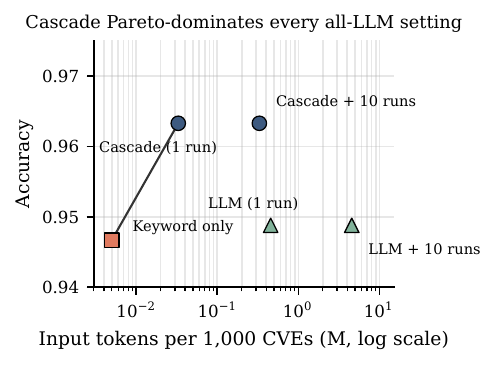}
  \caption{Cost--accuracy plane: the cascade is above and to the left of every all-LLM
  setting, and ten-run configurations buy nothing measurable on Opus~5 --- they exist only
  to produce the escalation signal. Per-class F1 is in Fig.~\ref{fig:perclass}.}
  \label{fig:pareto}
\end{figure}

Table~\ref{tab:models} and Fig.~\ref{fig:sweep} give the full cross-model sweep
underlying \S\ref{sec:eval-crossmodel}; Table~\ref{tab:ops} shows the risk--coverage
curve behind \S\ref{sec:eval-defer}; Table~\ref{tab:psens} reports the
whitespace-perturbation measurement of \S\ref{sec:abl-prompt}; and
Fig.~\ref{fig:pareto} plots the cost--accuracy Pareto plane behind
\S\ref{sec:abl-cost}.

\noindent\textbf{Keyword baseline (11 patterns, case-insensitive, matched in order; no match
$\rightarrow$ Other).} XXE: \texttt{xml external entit},
\texttt{\textbackslash bxxe\textbackslash b}, \texttt{external entity}. SSRF:
\verb|server[- ]side request forgery|, \texttt{\textbackslash bssrf\textbackslash b}. RCE:
\texttt{remote code execution}, \texttt{arbitrary code}, \texttt{command execution},
\texttt{code injection}, \texttt{command injection}, \texttt{execute .* code}.

\begin{table}[t]
\centering
\caption{Model sweep extract, identical prompt and 219-CVE set, greedy decoding. ``Tied''
marks models not statistically distinguishable from the best ($p > 0.05$, exact McNemar);
DeepSeek-R1 without thinking sits just outside at $p = 0.031$. ``Out tok'' is the mean
output length. All sixteen configurations are in Fig.~\ref{fig:sweep} and the released
artifact.}
\label{tab:models}
\small
\setlength{\tabcolsep}{4pt}
\begin{tabular}{@{}llccc@{}}
\toprule
\textbf{Model} & \textbf{Type} & \textbf{Acc.} & \textbf{Tied} & \textbf{Out tok} \\
\midrule
Claude Opus 5    & closed      & 0.991 & n/a & 126 \\
DeepSeek-R1 (think) & open-weight & 0.977 & yes & 476 \\
GLM-5            & open-weight & 0.977 & yes & 73 \\
Llama 3.3 70B    & open-weight & 0.977 & yes & \textbf{49} \\
Mistral Large    & open-weight & 0.977 & yes & 64 \\
Gemma 3 27B      & open-weight & 0.968 & yes & 61 \\
Claude Haiku 4.5 & closed      & 0.968 & yes & 115 \\
DeepSeek-R1      & open-weight & 0.964 &     & 417 \\
Claude Sonnet 4.5& closed      & 0.936 &     & 119 \\
Llama 3.1 8B     & open-weight & 0.767 &     & 79 \\
\bottomrule
\end{tabular}
\end{table}

\begin{table}[t]
\centering
\caption{Risk--coverage for label agreement on the 299-CVE relabeled subset of the pool
(\S\ref{sec:impl}), $N = 10$ runs.}
\label{tab:ops}
\small
\begin{tabular}{@{}ccccc@{}}
\toprule
\textbf{Coverage} & \textbf{Accepted} & \textbf{Escalated} & \textbf{Acc.} & \textbf{Err.\ left} \\
\midrule
0.50 & 150 & 149 & 0.940 & 9 \\
0.70 & 209 & 90 & 0.947 & 11 \\
0.90 & 269 & 30 & 0.955 & 12 \\
0.95 & 284 & 15 & 0.958 & 12 \\
1.00 & 299 & 0 & 0.950 & 15 \\
\bottomrule
\end{tabular}
\end{table}

\begin{table}[t]
\centering
\caption{Prompt variants differing only in whitespace, greedy decoding, $n = 219$.
``Flips'' counts labels changing between any two variants.}
\label{tab:psens}
\small
\setlength{\tabcolsep}{4pt}
\begin{tabular}{@{}lccccc@{}}
\toprule
\textbf{Model} & \textbf{Ind.} & \textbf{APO} & \textbf{Ded.} & \textbf{Range} & \textbf{Flips} \\
\midrule
Claude Opus 5     & 0.991 & 0.991 & 0.986 & 0.46 & 2 \\
Mistral Large     & 0.973 & 0.968 & 0.973 & 0.46 & 4 \\
Claude Haiku 4.5  & 0.968 & 0.964 & 0.964 & 0.46 & 5 \\
Claude Sonnet 4.5 & 0.936 & 0.968 & 0.977 & \textbf{4.11} & 9 \\
\bottomrule
\end{tabular}
\end{table}

\end{document}